\documentclass[resetfootnote]{aastex702}

\newcommand{\Msun}{\ensuremath{\, {M}_\odot}}

\newcommand{\wCen}{$\omega\,$Cen}

\newcommand{\N}{$^{14}$N} 
\newcommand{\z}{$z$}

\graphicspath{{./}{figures/}}

\begin{document}

\title{
Little red dots and N/O rich AGN: 
the concomitant evolution of a surrounding  Nuclear Star Cluster and its AGB stellar winds and dust
}
\shorttitle{The lifetime of the LRD phase in the LRD\_AGB model}

\author[orcid=0000-0003-4697-0945,sname='D'Antona']{Francesca D'Antona}
\affiliation{INAF-- Osservatorio Astronomico di Roma, Via Frascati 33, 00078 Monteporzio Catone (Roma), Italy}
\email[show]{francesca.dantona@inaf.it}  

\author[0000-0003-2442-6981]{Flavia Dell'Agli}
\affiliation{INAF-- Osservatorio Astronomico di Roma, Via Frascati 33, 00078 Monteporzio Catone (Roma), Italy}
\email{flavia.dellagli@inaf.it}

\author[0000-0002-5026-6400]{ Paolo Ventura} 
\affiliation{INAF-- Osservatorio Astronomico di Roma, Via Frascati 33, 00078 Monteporzio Catone (Roma), Italy}
\email{paolo.ventura@inaf.it}

 \author[0000-0002-4985-3819,sname=Maiolino,gname=Roberto]{Roberto Maiolino}
\affiliation{Kavli Institute for Cosmology, University of Cambridge, Madingley Road, Cambridge, CB3 0HA, UK 12} \affiliation{Cavendish Laboratory, University of Cambridge, 19 JJ Thomson Avenue, Cambridge, CB3 0HE, UK}
\email{<rm665@cam.ac.uk>}

\author[0000-0001-8121-6177]{Roberto Gilli}
\affiliation{INAF -- OAS, Osservatorio di Astrofisica e Scienza dello Spazio di Bologna, via Gobetti 93/3, I-40129 Bologna, Italy}
\email{roberto.gilli@inaf.it}

\author[0000-0002-6175-0871]{Francesco Calura}
\affiliation{INAF -- OAS, Osservatorio di Astrofisica e Scienza dello Spazio di Bologna, via Gobetti 93/3, I-40129 Bologna, Italy}
\affiliation{Dipartimento di Fisica e Astronomia Augusto Righi, Universit\`a degli Studi di Bologna, Via Gobetti 93/2, I-40129, Bologna, Italy}     
\email{francesco.calura@inaf.it}

\author[0000-0002-1660-9502]{Xihan, Ji}
\affiliation{Institute for Astronomy, School of Physics, Zhejiang University, 310058 Hangzhou, China}
\affiliation{Kavli Institute for Cosmology, University of Cambridge, Madingley Road, Cambridge, CB3 0HA, UK 12} \affiliation{Cavendish Laboratory, University of Cambridge, 19 JJ Thomson Avenue, Cambridge, CB3 0HE, UK}
\email{<jxhloading@gmail.com>}

\author[0000-0001-7506-930X,sname=Milone,gname=Antonino]{Antonino P. Milone}
\affiliation{ Dipartimento di Fisica e Astronomia ``Galileo Galilei'', Univ. di Padova, Vicolo dell'Osservatorio 3, Padova, IT-35122}
\email{fakeemail3@google.com}

\author[0000-0002-1128-098X]{Marco Tailo} 
\affiliation{ Dipartimento di Fisica e Astronomia ``Augusto Righi", Universit\`a degli Studi di Bologna, Via Gobetti 93/2, I-40129 Bologna, Italy}
\email{mrctailo@gmail.com}

\author[0000-0003-2742-6872]{Enrico Vesperini}
\affiliation{Department of Astronomy, Indiana University, Bloomington, IN 47401, USA}
\email{evesperi@iu.edu}

\author[0000-0002-1276-5487]{Anna Fabiola Marino} 
\affiliation{INAF -- Osservatorio Astronomico di Padova, Vicolo dell’Osservatorio 5, 35122 Padova, Italy}
\email{fakeemail3@google.com}




\begin{abstract}
Signatures of extreme proton-capture processing in the spectra of high--\z\  systems  evoke  processing sites similar to those acting during the formation of the second population stars in galactic globular clusters (GC). A high N/O traces these reactions in some galaxies at high redshift and in a fraction of little red dots (LRD), but the recent detection of an  Al–Mg anticorrelation in four very low metallicity LRDs at z$\simeq$7, if confirmed, provides stronger evidence of the connection with nucleosynthesis sites alike those in forming GC. We show that these anomalous  abundances are consistent with the nucleosynthesis in the envelopes of massive asymptotic giant branch (AGB) stars at [Fe/H]$\simeq$--2.5. The coevolution of a nuclear star cluster (NSC) with its central accreting supermassive black hole (SMBH) predicts that these systems collect N--rich gas, processed by hot bottom burning, lost in low velocity winds  by the AGB stars of the NSC. This simple scenario helps to identify the source of both the neutral gas and dust necessary to reproduce the spectral shape in models in which LRDs trace a phase of accreting SMBH evolution seen through an equatorial neutral dense gas and dust structure. The evolution of the carbon abundance in the composition of the AGB ejecta in evolving NSC systems may be the key element of  the end of the LRDs stage, fixing its whole timescales to $\sim 300$\,Myr from the last star formation burst.
\end{abstract}


\section{Introduction} 
The James Webb Space Telescope (JWST) discovered high--redshift, low metallicity (mass fraction Z$\sim$0.1Z$_\odot$) young galaxies, hosting gas with bright ultraviolet emission lines implying a nitrogen to oxygen ratio above the solar value \citep[e.g.][]{bunker2023,castellano2024, napolitano2024, marques2024} and much larger that the values typical of low--redshift systems, as local dwarf galaxies and  extragalactic H\,II regions \citep{berg2019, berg2020, izotov2023}, having sub solar oxygen.  This finding prompted the exploration of models to understand the origin of the peculiar abundances \citep[e.g.][]{marques2024, ji2024, ji2026}. 
Interestingly, the high values of N/O are found mainly in the densest regions of the systems \citep{thakurdesai2026}, in particular  for those hosting a young AGN recognized from the presence of a broad line region (BLR), close to the accreting black hole (BH) \citep{ji2024}. In addition, \cite{isobe2025} detect the NIII] quintuplet line at $>2\sigma$, and high electron density in  the stacked spectra of the BLR of 20  Type-1 AGNs, while it is not detected in similar stacking of Type\,II AGNs and in a no-AGN sample. They suggest that  this indicates high N/O and dense gas, alike in the high--\z\ N-rich galaxies. In the following we limit the discussion to these N--rich galaxies probably including an AGN (hereafter referred to as NRG\_AGN).\\
Based on these data, many works have dealt with modelling of the high N/O ratios \citep[e.g.][]{kobayashi2024, senchyna2024, rizzuti2024, mcclymont2025} and many suggested a connection between the N/O rich regions and the formation of the Nitrogen rich ``multiple populations" of Globular Clusters \citep[e.g.][]{charbonnel2023, renzini2023, dantona2023, dantona2025,  marques2024}, as the same existence of massive BH inside the N-rich region can be connected to the BH formation and merging inside the cluster \citep{portegieszwart2002, vesperini2010bh, giersz2015, rantala2024, rantala2026, partmann2025, partmann2026,  vandonkelaar2026, mayer2025}. Massive BH 
seeds may result from the evolution of very massive (VMS) or supermassive stars (SMS) formed through runaway collisions \citep{fujii2024, lahen2025}, the N-rich gas may result from the accretion--wind evolution of SMS \citep{gieles2018}, or winds of very massive stars \citep[VMS,][]{vink2023}, or it may be due to the evolution of more standard massive Wolf--Rayet stars \citep[e.g.][]{kobayashi2024}. These and other popular proposals imply that the formation of the cluster and of the seed BH, and the outflows of N-rich gas all occur on a short lifetime, of the order of very few Myr. In some instances, one may envisage that the event repeats following successive bursts of star formation for a single accreting BH system, nevertheless we are dealing with total lifetimes of the N-rich phase of a few million years.\\ 
Even more intriguing is the presence of N--rich emission from Little Red Dots (LRD). The determination of  quantitative N overabundance and of its frequency is still incomplete: ultra--deep rest-frame UV spectroscopy of four UV-bright LRDs reveals nitrogen enhancement in all of them \citep{tang2026}.
Strong N III] or N IV] emission  is also present  in  56$\pm$14\% of a subsample of 18 UV bright LRDs in their sample of 122 objects, and high--ionization UV lines are present in $12.5^{+23.7}_{-10.4}$\% of their samples \citep{tang2025}. \\
While the number of N--rich high--z galaxies monitored is still quite low \citep[$\sim$20 objects at z$>$2, with $\log$(N/O)$\gtrsim$--1,][]{ji2026}  leaving substantially underexplored the extent of N--enhancement in the early Universe,
LRD are a much more consistent sample of objects \citep{akins2025}. In the following, we follow only one among the main literature interpretations of their spectra, that the spectrum shape results from the presence of an accreting central SMBH, whose accretion disk is heavily embedded in dense neutral gas clumps \citep[see. e.g.][]{inayoshimaiolino2025} and in a non negligible amount of dust.
The geometry of this gas remains poorly constrained, and several configurations have been proposed, ranging from fully covering, cocoon-like envelopes \citep{naidu26, rusakov2026_LRDcocoons} to distributions of clouds with relatively low covering factors \citep{madau26}. In either scenario, however, the gas must attain sufficiently high column densities to become Compton-thick and effectively obscure the X-ray emission \citep{maiolino25}, because one of the striking properties of the new population of broad-line AGNs discovered by JWST, which includes the LRDs \citep{matthee24}, is their lack of X-ray emission \citep{maiolino25,mazzolari25,comastri26}. Together with the absorption features superimposed on their broad Balmer emission lines and the prominent Balmer break observed in their rest-frame UV/optical spectra, this also points to the presence of dense gas ($n_e\sim10^{9-11} \; \mathrm{cm}^{-3}$) surrounding LRD nuclei \citep{inamaio25}. 
Furthermore, if the black hole growth proceeds at super-Eddington rates, as often hypothesized for JWST broad-line AGNs, strong Compton cooling is expected to produce an intrinsically (i.e. before absorption) steep X-ray spectrum\citep{pacucci24}. This would further hinder the detection of the hard X-ray photons that are typically sampled in LRDs because of their high redshifts \citep{pacucci24,tortosa26}. \\
If 10\% or even more of the LRD spectra show high nitrogen, can we attribute the N--rich phases to very short evolutionary phases of recently formed stars? If LRDs represent the most active accretion phases during which the BH mass increases from an original  massive (10$^3$--10$^5$\Msun) or stellar mass (50--100\Msun) seed up to $\sim10^8$\Msun, or even up to the SMBH stage of $\sim$10$^9$\Msun\  already present in high redshift quasars at \z$\sim$6 \citep{fan2023},  there is no reason  why a random phases of this growth is often  close to the few Myr of formation and evolution of massive stars or SMS, when the environment gas can become N--rich. As a consequence, we should conclude that  the N--rich periods  must be quite longer than a few million years. This statement does not imply that in the young N--rich high--\z\ galaxies we can not see N--rich gas due to the evolution of massive stars or VMS\footnote{According to \cite{chen2026}, the assorted complex spectral features of GNz11 may require the presence of an AGN in the nuclear region, surrounded by dense young stellar clusters hosting O stars and the VMS responsible for the production of  N--rich gas. We can foresee that the dynamical evolution of the system will result in merging of these young clusters into the central regions, so the following stages will be guided by the winds of their AGBs, similar to what we describe in Sect.\,\ref{sec:multiburst}}, but only that this can not be true for most of the NRG\_AGN, and in particular it looks improbable for LRDs. \\
This lifetime problem is overcome and much relaxed when attributing the N--rich gas to the evolution of the AGB stars of the putative cluster containing the seed BH. The basic ``AGB scenario"  has been one of the first proposals to be put forward for explaining the anomalous composition of a good fraction of the stars hosted in GC 
The p--captures on light elements that provide the chemical anomalies result from the hot bottom burning (HBB) occuring at the plain convective border of massive AGB stars during the thermal pulse phase. The AGB model for standard GC \citep{ventura2001, dercole2008, dantona2016, dercole2016} is consistent with many aspects of the GC chemistry difficult to explain in other models \citep[see, e.g.,][]{ventura2011, ventura2012} and with most of the important dynamical signatures of the multiple populations \citep[e.g.][]{dalessandro2019}. The initial 1D estimates by \cite{dercole2008} have been also confirmed in complete 3D hydro-simulations \citep{calura2019, yaghoobi2022}.
 In its standard formulation, the AGB model concerns the wind evolution of 
 massive AGB\footnote{
 The age range of the massive AGB stars invoked in the AGB models for  GCs is much shorter  than the often quoted gigayears timescale on which also the lower mass AGB stars evolve, that refers mostly to lower masses becoming  C--stars.} 
stars in the range $\sim$\,4.5--8\Msun, spanning the approximate age range 40--120\,Myr from the cluster formation.  The qualitative and quantitative agreement of these models with the observations in standard GCs is remarkable. 
As for all stellar models, the results depend on many uncertain parameters
\citep[see][for a recent summary]{dantonaventura2026}: the HBB temperatures are very much dependent on the efficiency of the convective model employed, and the ejecta composition depends on the mass loss rates of these phases. But AGB stars are well known and well observed, so the most critical parameters can be calibrated and compared to very different kind of observations. Further, it is {\it plain convection} which transports the processed gas through the whole envelope, and not an arbitrary mixing. \\
A good reason to extend the role of stellar evolution in standard GCs to high--\z, accreting AGN hosting systems is that a compact stellar cluster is the most probable environment where either stellar or intermediate mass seed(s) BHs may form  \citep[see][and references therein]{neumayer2020AAR} and grow thanks to following intense accretion episodes. It is also possible that the NSC born at very low metallicity allow the direct formation of massive seeds \citep[see, e.g.][for the variety of formation channels]{mezcua2017}. An even more extreme model, a very massive star cluster (10$^9$\Msun) feeding a central BH has been proposed as the main source for the AGN mass growth, entirely through stellar winds, notably by \cite{norman_scoville1988}.\\
A stellar system surrounding BH seeds which in due time will reach the SMBH--quasar stage differs from a standard GC: it must be very compact, consistent with the definition of nuclear star cluster (NSC) \citep{ferrarese2006, neumayer2020AAR}, because only systems with high escape velocity  easily retain the newborn BHs in spite of their natal kicks and of the gravitational recoil kicks produced during two black hole merger episodes favored by  dynamical interactions, and occurring on relatively short timescales in NSCs \citep{antonini2019,kritos2023}. \\
The main accretion episodes on the seed BH will be consequence of external infall of gas, and the most credited scenarios suggest that cycles of super--Eddington mass accretion rates are necessary to grow efficiently the mass \citep{madau2014, volonteri2015}. The infall episodes are probably associated to new bursts of star formation, adding new star systems to the initial cluster.  This scheme conforms to the idea that star formation in the early Universe occurs mostly in bursts \citep{adamo2025,mcclymont2025,stiavelli-ricotti2026} and allows to sketch still simple models for the coevolution of a NSC with its central BH. \\
In the following we show that the AGB model predicts correctly the Mg--Al anticorrelation, we show that a simple multi--burst NSC model evolution is consistent with the most important features of LRD spectra and suggests an important role for the AGB dust to determine the global lifetime for the entire phase.

\begin{figure}
\centering
\includegraphics[width=9.cm]{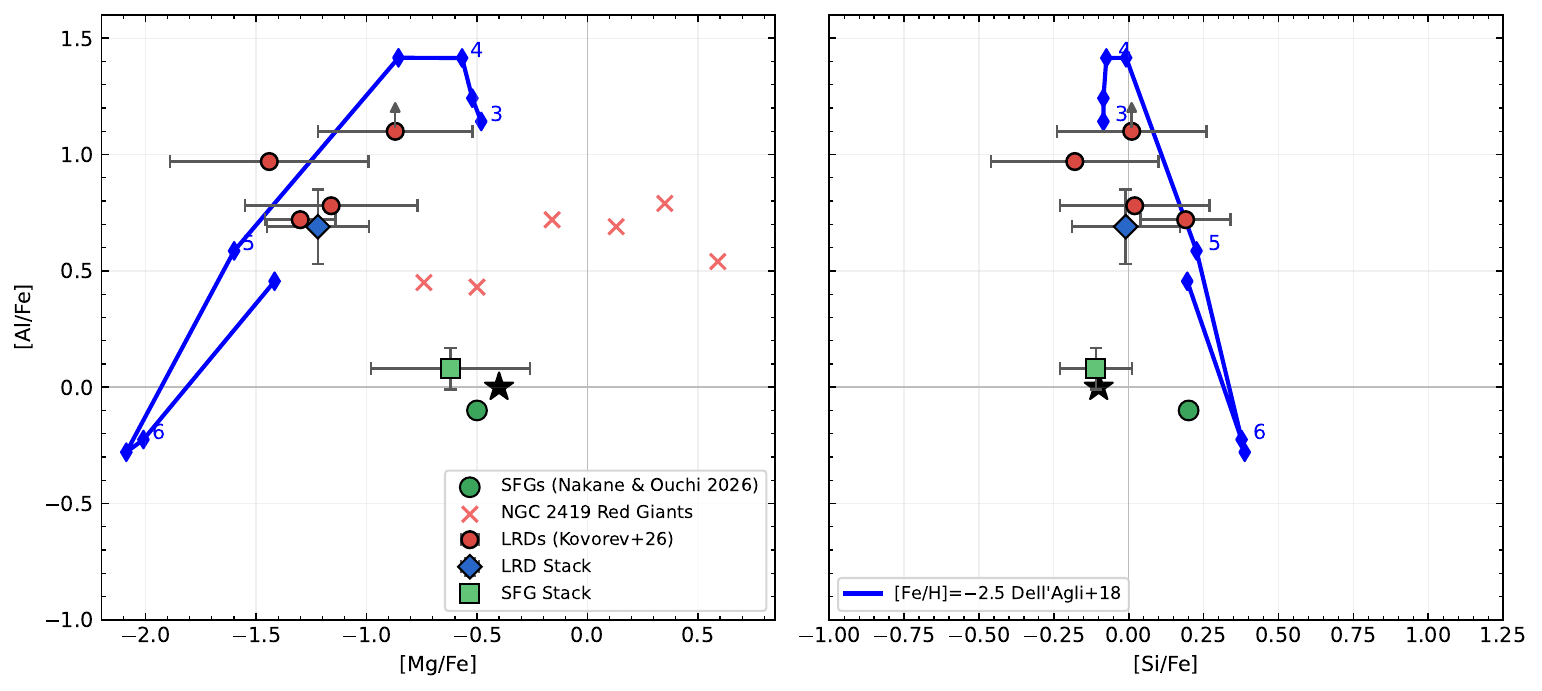}
\caption{ In the plane [Al/Fe] versus [Mg/Fe] (left panel) and [Si/Fe] (right panel) we show the comparison between the composition of the ejecta of AGB models by \cite{dellagli2018} for [Fe/H]=--2.53 for different masses from 7 to 3\Msun (blue diamonds with lines, some masses are labelled). The observed data points are taken from \cite{kokorev2026} and refer to 4 LRDs (red circles), their stacked abundances (blue diamond), to the Star Forming Galaxies location by \cite{nakane_ouchi2026} (green circle) and the stacked value (green square), plus the location of some giants in the GC NGC\,2419 \citep{cohenkirby2012}. The black stars represent the initial abundances of the models: for Mg the abundances have been scaled from [Mg/Fe]=0.4 and [Si/Fe]=0.4.}
\label{fig:figure1}
\end{figure}
\section{Aluminum and Magnesium abundances in LRDs } \label{sec:kokorev}
\begin{figure}
\centering
\includegraphics[width=9.cm]{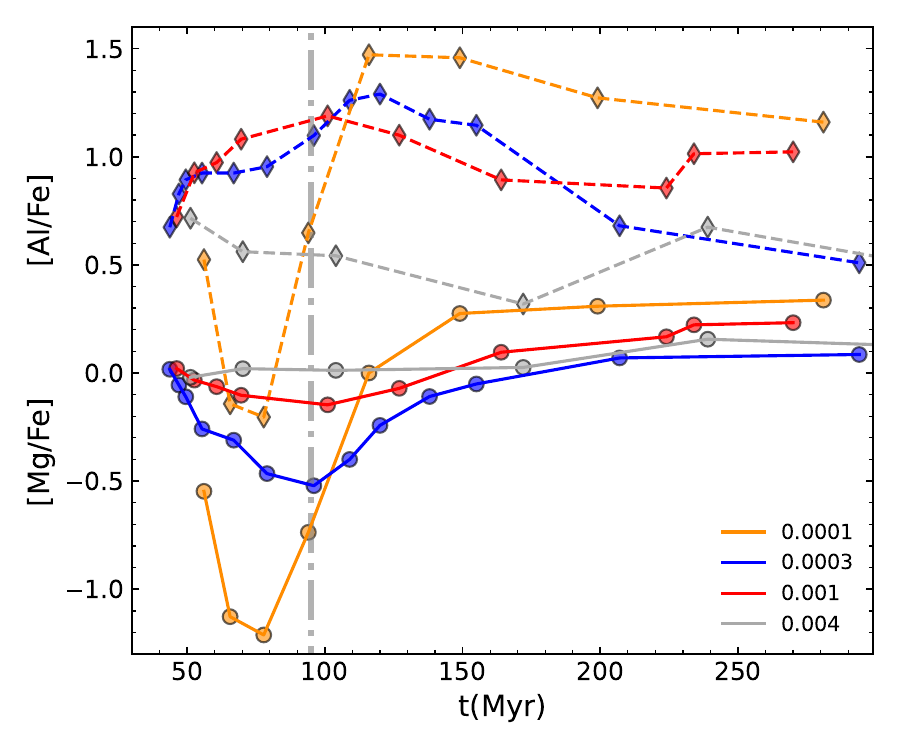}
\caption{ [Mg/Fe] (full lines and circles) and [Al/Fe] (dashed lines and diamonds) abundances in the ejecta of AGBs, for different metallicities, labelled by the metal mass fraction Z. Models are from \cite{ventura2013, dellagli2018} plus additional unpublished results. The [Mg/Fe] and [Al/Fe] values are referred to initial solar--scaled abundances. In the models the initial values are [Al/Fe]=0 for all metallicities,  [Mg/Fe]=0.2 for Z=4$\times 10^{-3}$ 
and [Mg/Fe]=0.4 for the other  values.  }
\label{fig:figure3}
\end{figure}

It is clear that the presence of high N/O ratios in the gas of young high-\z\ galaxies is a very generic signature of proton--capture processing at high temperature (T$>$30\,MK), occurring in a variety of stellar conditions. For this reason, the high aluminium and very low magnesium abundances in four LRDs at \z$\sim$7, in a very low metallicity environment \citep{kokorev2026} found in the SPURS spectroscopic observation program \citep{chen2026}  is very significant, as it would be a signature of much larger temperatures (T$\gtrsim$70--100\,MK) of operation of the p--capture chains. 
In fact, the authors resort to a model of supermassive stars (SMS) as basis of the LRD spectrum, following recent models by \cite{chisholm2026, nandalloeb2026, martins2026}. If the SMS mass is in the range 10$^{3.6-4.7}$\Msun,  and the core material is fully mixed and lost in surface winds at an early stage of the core hydrogen burning (T$_{\rm c} \sim  75$\,MK)  this wind has the required Mg depletion and Al enhancement, 
Such models have no kind of observational constraints and require additional parametric requests, as the full convective mixing through the whole star (while models {\it do not show} full convection in this phase, but radiative, convective and semi-convective regions) and mass loss at a the right point of p--processing, close to the beginning of the core H--burning.  \\
While the authors state that AGB models do not reach HBB temperatures high enough to deplete Mg, this applies to the specific models they consider, by \cite{karakas2010, doherty2014} that also find high C--abundances  \citep{dantonaventura2026} and do not predict  the generally low  C/O values \citep{ji2026} of the N/O rich high--z galaxies, which are instead reproduced by the models by  \cite{dantona2023, dantona2025}.\\
We see in Fig.\,\ref{fig:figure1} that the ejecta composition of the AGB models published by \cite{dellagli2018}  for [Fe/H]=--2.53 are good agreement  with the SPURS\_LRD results for Mg and Al, for initial masses in the range 4--5\Msun, namely for ages of the evolving AGBs of $\sim$\,90\,--140\,Myr, very reasonable for  NSCs containing LRDs at  \z=7.  This age is incompatible with hypothesis that a now--evolving SMS is the origin of the LRD spectrum ---as assumed by \cite{kokorev2026}--- but it is perfectly compatible with the standard AGN model surrounded by  neutral gas. \\
If confirmed 
the discovery of a strong Mg--Al anticorrelation in the 4 SPURS\_LRDs at \z$\simeq$7 becomes an additional signature that the chemical anomalies of the gas seen in these LRDs can come from the AGB ejecta of the stars of an NSC surrounding their AGN, whose BH was born and coevolving with the NSC itself. \\
Further detection of Al enhancement in other objects would strengthen this result. As a guideline, in Fig.\,\ref{fig:figure3} we provide the [Al/Fe] and [Mg/Fe] in the ejecta of AGBs for different total metallicities Z (in mass fraction), as a function of the evolving time. We see that Mg has noticeable variation only at low metallicity, and it is no longer subject to variation when Z=4$\times 10^{-3}$. 
The increase in Al is more conspicuous,  by 0.5--1.5\,dex at all metallicities, and non standard abundances may remain easily detectable also is the ejecta are diluted with external infall gas. We conclude that Al may provide an interesting signature of anomalies to be looked at in LRD spectra. We warn that there systematic uncertainties in the determination of  Al and Mg abundances from UV lines in the complex spectra of LRDs  \citep[e.g.][]{sneppen2026}, that  must be carefully understood and quantified before they can be assumed as reliable chemical signatures.
\section{Is there dust absorption in a very low [Fe/H] NSC at ages $\sim 100$\,Myr? }
\label{sec:singleburst}
\begin{figure}
\centering
\includegraphics[width=9.cm]{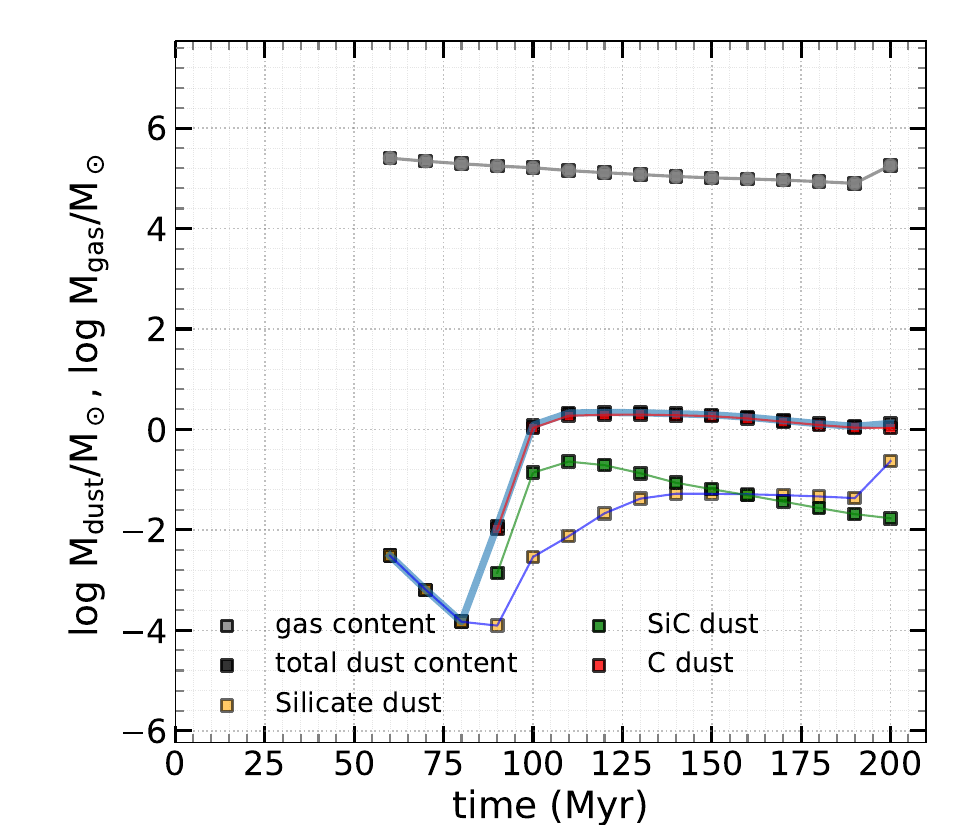}
\caption{ Evolution of gas and dust ejecta as a function of time, following a burst forming 3$\times 10^7$\Msun of stars following a standard Kroupa initial mass function at [Fe/H]=--2.53. }
\label{fig:figure2}
\end{figure}

Contrary to early claims, most LRDs are characterized by hot dust emission (typical of AGN), which is seen both in stacked spectra and in individual sources \citep{juodzbalis2024, delvecchio2025, perez2026, lin2026, ji2026lrd, brazzini2026}. Such dust maybe responsible for the reddening of the observed spectrum \citep{madaumaiolino2026LRD1, brazzini2026, madau+2026}. Supernova explosions following recent star formation events, or  tidal disruption events (TDE) occurring close to the central BH \citep{inayoshi2024} are often invoked as the sources of dust in LRDs. We argue that recent supernovae are unlikely to be the dust source  in the four SPURS LRDs, because bursts of star formation would easily increase the global iron content of the gas in such a low metallicity environment, but the initial supernovae dust could survive for a long time, if dust remains in the dense gas environment at not too high temperature \citep[][and references therein]{schneidermaiolino2024, calura2026}, where subsequent grain growth through the accretion of gas-phase metals onto pre-existing grains could also contribute to the dust budget increase \citep{calura2014}. We now look into whether the AGB model we have proposed to explain the Mg–Al anticorrelation can also provide the required amount of dust, in spite of the very low metallicity and the early age of the system. We consider the evolution of a cluster with
 a stellar mass of 3$\times 10^7$\Msun, whose stars are born in a single burst at [Fe/H]=--2.5,  with a mass distribution following a standard \citet{kroupa2001} initial mass function in the mass range 0.1--100\Msun. We plot in Fig.\,\ref{fig:figure2} the gas and dust released from the evolving AGB stars, as a function of time. The values of mass in ordinate are  the total amounts released in each timestep of 10\,Myr. The dust production follows \cite{ventura2012}, and is computed explicitly for the \cite{dellagli2018} evolutions. A full summary of these dust yields can be found in \cite{schneidermaiolino2024}.
In the age range 100-140\,Myr we see that the gas released amounts to $\sim 10^5$\Msun, and the dust is  2-4\Msun. We only consider dust formation and assume that it does not suffer destruction, so the total amount  can accumulate and reach  $\sim$10\Msun\ at 140\,Myr. This is very close to the value of $\sim 20$\,\Msun of dust estimated by \cite{madaumaiolino2026LRD1} from their SED fitting  adopting a typical Galactic--like visual extinction coefficient $\kappa_V\sim 2-4\times10^4\ {\rm cm^2\,g^{-1}}$.  
An important factor in this estimate is the visual extinction coefficient. In fact, a point in favor of our AGB ejecta is that {\it most of our dust is made up of carbon grains}, whose absorption properties and grain distribution size are in favor of larger extinction for the same amount of dust mass \citep[e.g.][]{drainelee1984}. {\it This unusual dust composition from massive AGB stars is due to the very efficient HBB taking place at such low metallicity, processing O to N so well that the O abundance becomes lower than carbon, C/O is $>$1 and C makes up most of the dust grains}.  We conclude that the NSC AGN single–burst model can explain both the Mg–Al anticorrelation and the dust content in the SPURS LRDs.
In conclusion, the AGB\_NSC model shows many interesting favorable aspects to interpret  these four very low metallicity LRDs of the SPUR sample.
\section{More typical metallicity in the NSC evolution and lifetime of the LRD phase}
\label{sec:multiburst}
\begin{figure}
\centering
\includegraphics[width=9.cm]{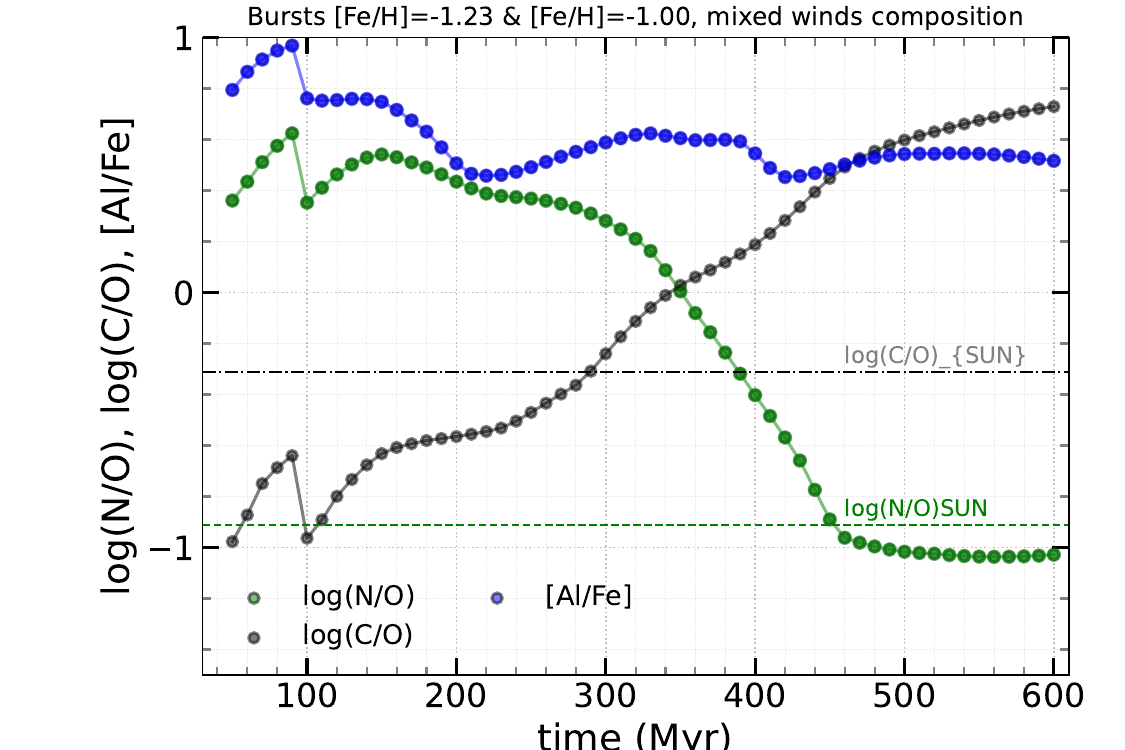}
\includegraphics[width=9.cm]{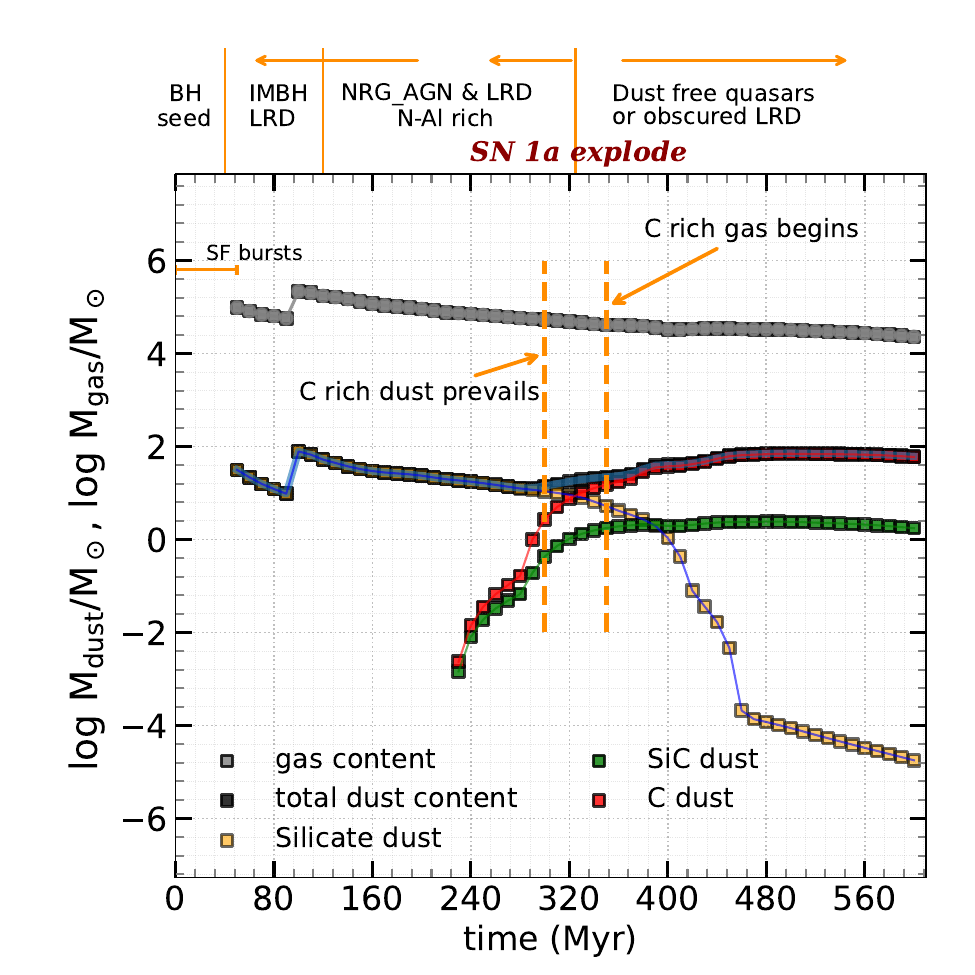}
\caption{Time evolution of the gas and dust ejecta from a NSC formed by a first bursts of star formation starting at time zero with a burst at [Fe/H]=--1.23 of 10$^7$\Msun, and a second burst of $2 \times 10^7$\Msun\ at [Fe/H]=--1.0 and time=50\,Myr. The total mass is $\sim 3\times 10^7$\,\Msun. 10\,Myr is the time interval between successive bursts. We follow the time evolution of composition of the fully mixed ejecta,  and plot in the top panel log(N/O), log(C/O) and [Al/Fe]: the composition shift to C/O$>$1 at t$\sim$350\,Myr. In the bottom panel we show the dust mass produced in each 10\,Myr timestep and provide a scheme of time evolution of the NSC\_AGN, showing the  time intervals within which we expect to find LRD type spectra and or NRG\_AGN objects. The time span of the possible LRD phase until the onset of C--star like composition in the winds depends on the choice of the star formation and masses of the bursts distribution,  and for more complex burst--type evolution it is to be placed at $\sim$300\,Myr after the last burst.}
\label{fig:figure4}
\end{figure}

The very low [Fe/H] of the SPURS LRDs is unusual, as LRD typical metallicity is $\sim$0.1 solar \citep[e.g.][]{nikopoulos2026}.  Also a single burst evolution for an NSC\_AGN system is unusual, as we expect many episodes of external gas infall on the initial system which gave birth to the seed BHs, as required by the super--Eddington accretion cycles \citep[e.g.][]{volonteri2015,madau2014} necessary to grow the BH to masses $\sim$10$^9$\Msun\ at \z=6 \citep{inayoshi2020}. Multiple bursts probably had a role in producing several ---if not all--- stellar populations present today in the massive galactic GC \wCen, which may be a remnant NSC of a disrupted dwarf galaxy, and hosts stars  born in separate bursts of star formation \citep{bellini2017} spanning a factor $\sim$30 in [Fe/H] \citep{johnson2009, marino2011wcen}. A connection between NSC\_AGB evolution and \wCen\ is suggested by \cite{dantona2025}, who show that  the exceptionally large $\log$(N/O)=+0.42$^{+0.13}_{-0.10} $\ found in the gas of the system,  GS\_3073, at \z=5.5, in the vicinity  of its massive BH of  $\sim 1.5 \times 10^8$\Msun \citep{ubler2023, ji2024} is indeed similar to the abundances of the pure ejecta of AGBs, which also reproduce the abundances in the ``extreme" populations of \wCen. \\
We show in Fig.\ref{fig:figure4} an example of evolution of NSC models, where star formation takes place at successive times. Here the NSC forms entirely in two massive bursts, separated by 50\,Myr,  with M=10$^7$\Msun\ and[Fe/H]=--1.23 and M=$2 \times 10^7$\Msun\ and [Fe/H]$= -1.0$. The IMF follows a standard \cite{kroupa2001} distribution for $0.1 \ge$M/\Msun$ \ge 100$.
The timesteps in the model are of 10\,Myr, the plotted gas and dust masses refer to the total amount lost during each timestep, and the composition reflects full mixing of the ejecta of the evolving masses of both populations. The ejecta composition, as well as the detailed dust mass and composition in the ejecta, are from the models by \cite{ventura2013,dellagli2018} updated for this purpose. The AGB winds release a considerable mass of gas and interesting quantities of dust at all time intervals. While in GCs this gas falls to the center of the cluster in a cooling flow and forms there the second generation stars, here we expect that a fraction of gas accretes on the central BH contributing to its growth, which anyway must be assisted by external infall. The composition of winds is shown in the top panel of Fig.\ref{fig:figure4}, only  for the ratios log(N/O), log (C/O) and [Al/Fe] which we are examining in connection with N--rich LRDs. We can expect N/O rich gas close to the AGN in a whole time span from $\sim$50 to $\sim$400\,Myr. At $\sim$350\,Myr we have an average C/O$>$1, while up to 300\,Myr C/O remains lower than the solar ratio. \\
In the bottom panel we show the gas and dust mass lost by the AGB in each time interval. Being the NSC very compact, at all times the AGB winds may be the source of the dense gas patches around the SMBH, producing the characteristic modulation of the LRD spectrum shape. The mass lost in dust may easily provide the  necessary spectrum reddening. An interesting transition in the dust composition occurs at $\sim$350\,Myr, where the Silicates produced by  the masses subject to HBB, leave the stage to Carbon grains \cite[a shift clearly shown in the first dust production models by ][]{ventura2012dust}.
\\
As far as we know, there are no LRDs with C rich gas: the only case of C/O ratio close to 1 is reported for the  LRD A744-45924  (UNCOVER-45924), at \z=4.46 by \cite{labbe2024}, and redetermined by \cite{ji2026} who find log(N/O)=0.20$^{+0.06}_{-0.05}$, and log C/O=--0.06$^{+0.06}_{-0.05}$. When the exploitation of LRD spectra will be more complete, we may assess whether  UNCOVER-45924 is indeed a ``transition" object, and the LRD phase ends close to the time of evolution of the 3.5--3\Msun\ in the NSCs. This would fix the duration of the LRD phase to some hundred million years from the formation of the (initial) NSC and of the seed BH (\z$\lesssim$9 for the earliest seeds), when some event precludes that these systems appear any longer with LRD features. 
The simplest reason for the stop of the LRD phase is that, soon or later, the accreting SMBH becomes an AGN powerful enough to fully dominate its neighbors, and the neutral hydrogen along the line of sight will be dispersed: this will move the spectrum from LRD to a classic Type\,II AGN. But for what reason this event should always occur before the gas composition shifts to C/O$>$1? We explore  two different possible reasons for this timing:
\begin{enumerate}
   \item {\it The change in dust composition and the increase in the dust absorption:}
The dust mass available at any stage of the NSC evolution is at the basis of that total absorption in the visual $A_V$\ necessary to achieve the typical shape of the LRD spectrum 
For a fixed geometrical configuration, $A_V$\  is proportional to the visual extinction coefficient  $k_V$, 
which itself  depends on the grain nature and grain size and distribution \citep[e.g.][]{drainelee1984}. Qualitatively, Carbon graphite or amorphous Carbon dust is much more absorbent than silicate or SiC dust in the visual and near infrared bands, for similar grain size distribution. The absorption coefficients of Silicates and Carbon graphite grains show differences by factors even well larger than two for a wide range of grain dimensions \citep{drainelee1984}.
Therefore, if the available silicate dust was providing an  $A_V \sim 3$\, sufficient to redden the spectrum, when the dust composition shifts from Si to C dust,  the absorption may increase enough to completely hide the AGN emission along the directions that modulated the LRD--type spectrum. From this transition time on, similar systems at this stage can be seen as little blue dots from the right viewing angles not subject to obscuration \citep{madaumaiolino2026LRD1}, but they disappear if they were seen as typical LRD.  Indications of Carbon dust absorbing the light of some of the distant AGN found by JWST have already been presented \citep{rodighiero2026}.
  \item{\it Analogy with the end of the formation of multiple populations in standard GC:}
the physical environment of the NSC winds enters into a phase that provokes the dispersion of the gas and dust  and leaves out the dust free quasar. 
In the AGB model for standard GCs we indeed have ample evidence that the cooling flow and the formation of the second generation stops well before carbon becomes increasingly present in the ejecta due to the operation of the third dredge up: this fixes the duration of the second phase of star formation to $\sim$100\,Myr. There are a few clusters in which a minor second population more rich in [Fe/H] and with enhanced CNO is present, and this can be explained by smaller star formation bursts up to some 130--150\,Myr \citep{dantona2016}. 
For the GC evolution, a fundamental role in the dispersion of the gas lost from the lower mass AGBs can be played by different energy sources activated in the cluster. \cite{dercole2008} identify the extra stationary energy source in the central cluster region either with  the  SN Type\,1a explosions,  or with the X--ray luminosity of low mass X--ray binaries, or with the UV flux from planetary nebulae. The possible role of SNIa is stopping the formation of multiple populations has been the first to be considered in \cite{dercole2008}. While recent 3D simulations show that the wind gas behavior is well more complex than in 1D schemes \citep{lacchin2021}, it is highly probable that even in the compact and massive NSC the peak epoch of SN\,1a explosions, taking place after the formation of the first massive  CO white dwarfs population, may be responsible for the the dispersion of the gas patches and the step out of the shadow of the UV bright quasar. 
\end{enumerate}

\section{Summary}
The results of this work can be summarized as follows:
\begin{enumerate}
\item  We propose that the NRG\_AGNs, galaxies at high redshift showing high N/O in the gas close to an inner Type 1  AGN, and the N/O rich LRDs belong to phases in the coevolution of accreting SMBH and forming NSC. 
\item Their atypical Nitrogen abundances are due to gas lost from the AGB stars of the NSC and conveyed into the central regions. More unequivocal signatures of the AGB role would be finding Al overabundances in the same gas, as suggested by the extreme anticorrelation Mg-Al, consistent with the predictions of our models,  found in the abundances of four very low-metallicity LRDs.
\item We look at the dust production in a single burst NSC at [Fe/H]=--2.5 and show that the same stars of 4--5\Msun\ which may be responsible for the Mg--Al anti correlation also produce a small amount of Carbon dust which may be sufficient to account for the LRD spectrum reddening. 
\item We elaborate on the timescale of survival of possible LRD phases during the evolution of massive AGBs in more complex NSC, subject to more than one burst of star formation having more standard [Fe/H]$\sim$--1,  and conclude that the LRD phase can last up to $\sim$300\,Myr from the last SF burst, but is over when the standard C--star evolution takes over HBB type evolution. At this stage, either the C--dust absorption properties increase the visual absorption enough to make the AGN spectrum invisible through the dust, or mechanisms linked to SN Type 1a explosions (like in more standard GC) disperse the gas around the AGN, and the standard quasar spectrum emerges. 
\end{enumerate}
It may be important to  explore  both these hypotheses, and  the consequences of the timescale set here for the LRD phase for the luminosity function of quasars and LRDs, as a function of redshift, a research topic still improving  \citep[e.g.][]{pizzati2025,loiacono2026}. In particular, a good starting point would be to find in the gas of NRG\_AGNs or of LRDs signatures of p--capture processing other than the simple CNO cycling.\\

\begin{acknowledgments}
F.D. thanks Eros Vanzella for illuminating discussions.
\end{acknowledgments}






\bibliographystyle{aasjournalv7.1}



\end{document}